\documentclass[twocolumn]{aastex701}

\usepackage{amsmath}
\usepackage{bm}

\begin{document}

\title{Probing Hadron Acceleration in the Corona of Cygnus X-3 with Neutrinos}

\author[0009-0003-7748-3733]{Qi-Rui Yang}
\affiliation{School of Astronomy and Space Science, Nanjing University, Nanjing 210023, China}
\affiliation{Key Laboratory of Modern Astronomy and Astrophysics (Nanjing University), Ministry of Education, Nanjing 210023, China}
\email{qr.yang@smail.nju.edu.cn}

\author[0009-0003-5285-8949]{Su-Yu Wan}
\affiliation{School of Astronomy and Space Science, Nanjing University, Nanjing 210023, China}
\affiliation{Key Laboratory of Modern Astronomy and Astrophysics (Nanjing University), Ministry of Education, Nanjing 210023, China}
\email{sywan2002@smail.nju.edu.cn}

\author[0000-0003-1576-0961]{Ruo-Yu Liu}
\affiliation{School of Astronomy and Space Science, Nanjing University, Nanjing 210023, China}
\affiliation{Key Laboratory of Modern Astronomy and Astrophysics (Nanjing University), Ministry of Education, Nanjing 210023, China}
\affiliation{Tianfu Cosmic Ray Research Center, Chengdu 610000, Sichuan, China}
\email{ryliu@nju.edu.cn}

\author[0000-0002-5881-335X]{Xiang-Yu Wang}
\affiliation{School of Astronomy and Space Science, Nanjing University, Nanjing 210023, China}
\affiliation{Key Laboratory of Modern Astronomy and Astrophysics (Nanjing University), Ministry of Education, Nanjing 210023, China}
\affiliation{Tianfu Cosmic Ray Research Center, Chengdu 610000, Sichuan, China}
\email{xywang@nju.edu.cn}

\correspondingauthor{Ruo-Yu Liu; Xiang-Yu Wang}
\email{ryliu@nju.edu.cn; xywang@nju.edu.cn}

\begin{abstract}
LHAASO has established Cygnus X-3 as a variable PeV gamma-ray source, but both the cosmic-ray acceleration site and gamma-ray production site remain uncertain. Motivated by similar accretion processes in microquasars and active galactic nuclei, we investigate the scenario where protons accelerated in the compact corona produce neutrinos  via interactions with the coronal X-ray photons and later contribute to the observed PeV gamma rays after escaping into the binary environment. In a compact corona with a strong magnetic field, protons can reach tens of PeV if their acceleration is close to the Bohm limit. Efficient $p\gamma$ interactions produce a gamma-ray-hidden TeV--PeV neutrino component, while $\sim25\%$ of the high-energy protons could escape through jet advection and subsequently interact with the surrounding gas and stellar radiation. We examine two limiting gas environments motivated by the proposed interaction between the Wolf--Rayet stellar wind and an accretion-driven disk wind. A dense stellar wind provides sufficient targets for the escaped protons in producing PeV gamma-rays without exceeding the  IceCube upper limit. A more tenuous disk-wind environment requires greater proton power, leading to stronger coronal neutrino emission, so this case faces a stronger neutrino constraint. Future neutrino observations can directly constrain the proton luminosity in the corona and thereby determine the contribution of escaped coronal protons to the observed gamma-ray emission. 
\end{abstract}

\section{Introduction}\label{sec:introduction}

High-energy neutrino observations have opened a direct view of cosmic-ray accelerators. NGC~1068, a nearby Seyfert galaxy, has been detected by IceCube with a significance of $4.2\sigma$ \citep{IceCube2022}. Its reported neutrino flux is significantly higher than the observed GeV gamma-ray flux and upper limits \citep{Ackermann2012}. This has motivated models in which high-energy neutrinos are produced in the compact corona of active galactic nuclei (AGNs), where the dense radiation field provides abundant targets for hadronic interactions while attenuating the accompanying gamma rays \citep{Inoue2020,Murase2020,Kheirandish2021,Murase2022,Eichmann2022,Kurahashi2022,Fiorillo2024_rec,Fiorillo2024_tur,Lemoine2025,Mbarek2026,LeBihan2026,Yang2026}.

Microquasars, as scaled-down analogs of AGNs due to their similar accretion, provide an opportunity to study similar processes around stellar-mass compact objects \citep{Mirabel1999,McHardy2006,Saade2024}. Hadronic emission from X-ray binary coronae has also been explored, including an application to Cyg~X-1 \citep{Fang2024}. Particle acceleration may occur near the compact object, at the jet base, farther along the jet, or where the jet interacts with surrounding matter \citep{LHAASO2025,Wang2025,Peretti2025}. Gamma-ray observations alone do not uniquely identify the acceleration site, since energetic particles can propagate out of the acceleration site before producing the observed gamma-ray emission.

Cyg X-3 is one of the most notable microquasars. It 	contains a compact object orbiting a Wolf--Rayet (WR) star every 4.8\,hr. The system has bright, strongly variable X-ray emission and relativistic outflows \citep{Hjalmarsdotter2008,Koljonen2010,Cangemi2021}. LHAASO recently detected variable gamma rays extending from about 0.06 to 3.7 PeV, with an indication of orbital modulation \citep{LHAASO2026}.  Several studies have modeled PeV particle acceleration in compact jets or outflows and subsequent gamma-ray production through interactions with stellar photons and wind material \citep{Kachelriess2025,Kachelriess2026,Zdziarski2026, Wei2025, Wan2026}. The variability favors a gamma-ray production site within or near the binary, but does not show where the parent protons were accelerated. Motivated by the similar accretion processes between microquasars and AGNs, we investigate whether the inner X-ray corona can supply the high-energy protons responsible for the PeV gamma rays. In this scenario, coronal protons are transported outward by the jet advection and escape into the binary environment, where they interact with the surrounding gas and stellar photons. The accompanying coronal neutrino emission provides a direct probe of this acceleration scenario.

\section{Particle Acceleration in the Corona}\label{sec:corona}

We adopt a black hole mass $M=5M_\odot$ as a benchmark while the nature and mass of the compact object are not firmly established. The flaring/hard-X-ray (FHXR) spectrum modeled by \citet{Koljonen2010} is used as a representative coronal photon field for the modeled high state, with an assumed duty cycle of $\zeta_{\rm duty}=0.4$ based on the LHAASO observations \citep{LHAASO2026}. We take a coronal radius $R_{\rm c}=10R_{\rm g}$, where $R_{\rm g}=GM/c^2$ is the gravitational radius, a Thomson optical depth $\tau_{\rm T}\simeq1$ \citep{Fabian2015}, and a coronal hard X-ray luminosity $L_X\simeq4\times10^{37}\,{\rm erg\,s^{-1}}$ in the 10--50 keV band. For an electron--proton plasma, the optical depth gives a characteristic particle density
\begin{equation}
 n_p\simeq n_e\simeq\frac{\tau_{\rm T}}{\sigma_{\rm T}R_{\rm c}}
 \simeq2.0\times10^{17}\,\tau_{\rm T}R_{\rm c,10}^{-1}M_5^{-1}\ {\rm cm^{-3}},
\end{equation}
where $R_{\rm c,10}\equiv R_{\rm c}/(10R_{\rm g})$ and $M_5\equiv M/(5M_\odot)$. We estimate the magnetic field by writing the X-ray luminosity as a fraction $\eta_X$ of the magnetic luminosity $L_B=B^2R_{\rm c}^2c/2$. With $\eta_X=0.1$, this gives
\begin{equation}
 B=\left(\frac{2L_X}{\eta_XR_{\rm c}^2c}\right)^{1/2}
 \simeq2.2\times10^7\,L_{X,37.6}^{1/2}\eta_{X,-1}^{-1/2}
 R_{\rm c,10}^{-1}M_5^{-1}\ {\rm G},
 \label{eq:B}
\end{equation}
where $L_{X,37.6}\equiv L_X/(4\times10^{37}\,{\rm erg\,s^{-1}})$ and $\eta_{X,-1}\equiv\eta_X/0.1$.
To avoid model-dependence of the acceleration mechanism, we phenomenologically write the acceleration timescale described by an efficiency $\eta_{\rm acc}\leq1$:
\begin{equation}
 t_{\rm acc}=\eta_{\rm acc}^{-1}\frac{r_{\rm L}}{c}
 \simeq5\times10^{-6}\,\eta_{\rm acc}^{-1}E_{p,15}
 L_{X,37.6}^{-1/2}\eta_{X,-1}^{1/2}
 R_{\rm c,10}M_5\ {\rm s},
 \label{eq:tacc}
\end{equation}
where $r_{\rm L}$ is the proton Larmor radius and $E_{p,15}\equiv E_p/(10^{15}\,{\rm eV})$. The value $\eta_{\rm acc}=1$ corresponds to the fastest acceleration at the Bohm-like limit.

We approximate the accretion disk radiation by a diluted thermal field with temperature $T=1.4\times10^7\,{\rm K}$ and inner radius $R_{\rm in}=3R_{\rm g}$. The photon density is $n_\gamma\sim2.5\times10^{21}R_{\rm c,10}^{-2}T_{7.15}^3\,{\rm cm^{-3}}$, where $T_{7.15}\equiv T/(1.4\times10^7\,{\rm K})$. Above the photomeson threshold, the approximate proton energy-loss time is
\begin{equation}
 t_{p\gamma}\sim(\widehat{\sigma}_{p\gamma}n_\gamma c)^{-1}
 \simeq2\times10^{-4}R_{\rm c,10}^{2}T_{7.15}^{-3}\ {\rm s},
 \label{eq:tpg}
\end{equation}
where $\widehat{\sigma}_{p\gamma}\simeq0.7\times10^{-28}\,{\rm cm^2}$ includes the mean inelasticity. 
The competition between acceleration and cooling determines the maximum proton energy. Equating Equations~(\ref{eq:tacc}) and (\ref{eq:tpg}) gives

\begin{equation}
 E_{p,\max}\sim38
 L_{X,37.6}^{1/2}\eta_{\rm acc}\eta_{X,-1}^{-1/2}
 R_{\rm c,10}M_{5}^{-1}T_{7.15}^{-3}\ {\rm PeV},
 \label{Eq:epmax}
\end{equation}
This remains below the confinement limit $eBR_{\rm c}\simeq 50\,L_{X,37.6}^{1/2}\eta_{X,-1}^{-1/2}\,{\rm PeV}$. Therefore, proton energies of tens of PeV require acceleration close to $\eta_{\rm acc}=1$ in this model.

\begin{figure*}[t]
\centering
\includegraphics[width=0.80\textwidth]{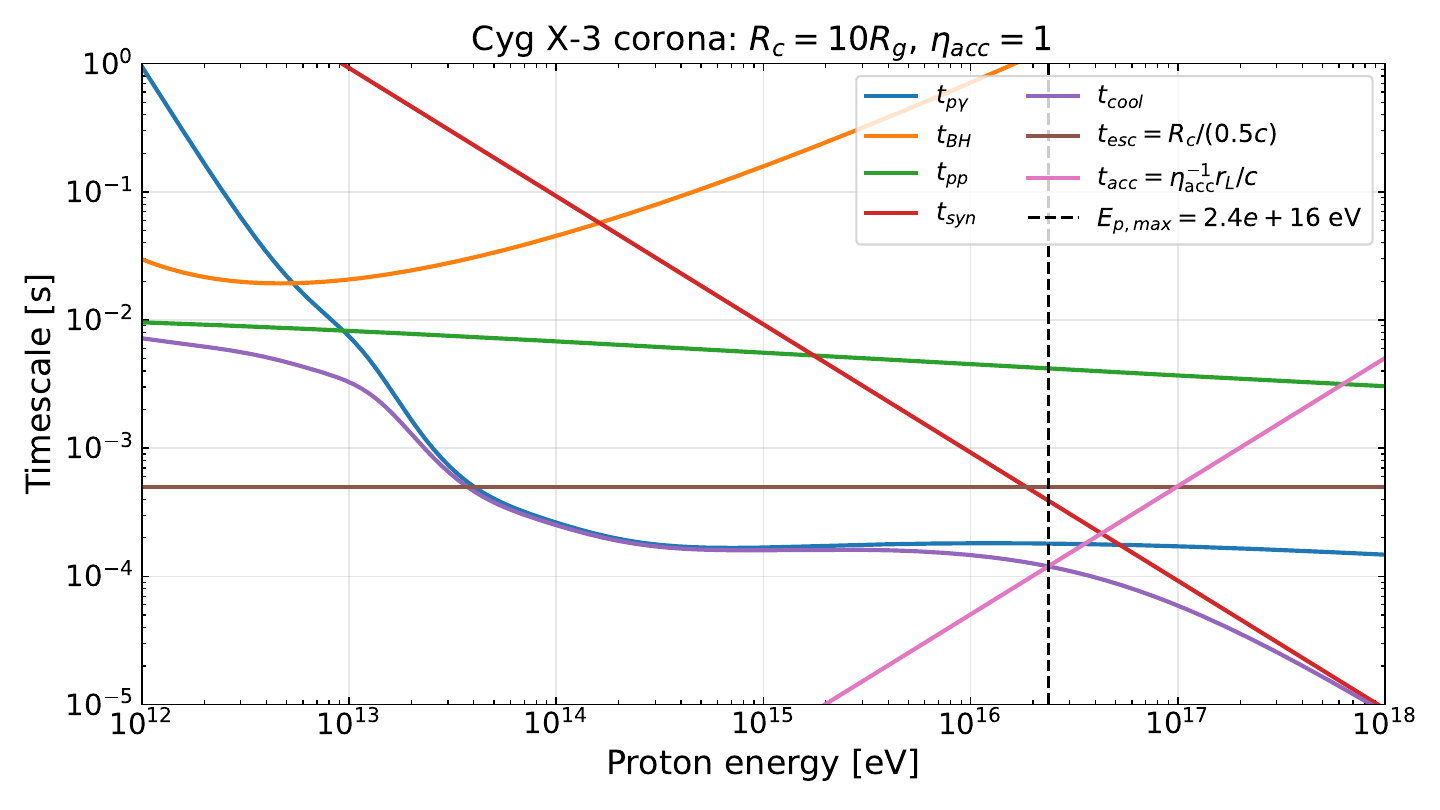}
\caption{Acceleration, cooling, and escape timescales for protons in the benchmark corona. The photomeson, Bethe--Heitler, $pp$, and synchrotron cooling times are shown in blue, orange, green, and red. The total cooling, advection, and acceleration times are shown in purple, brown, and pink, respectively. The vertical dashed line marks the maximum proton energy $E_{p,\max}\simeq2.4\times10^{16}\,{\rm eV}$, obtained by equating the acceleration and cooling timescales.}
\label{fig:timescales}
\end{figure*}

We assume an injected proton spectrum $Q_p(E_p)\propto E_p^{-s}\exp(-E_p/E_{p,\max})$ with $s=2$ in the corona, normalized above $1\,{\rm GeV}$ such that $\int_{1\,{\rm GeV}}^\infty E_pQ_p(E_p)\,dE_p=L_p$. Protons can interact with photons through photomeson and Bethe--Heitler processes, $pp$ interactions with the coronal gas, or lose energy through synchrotron radiation. Some protons may also escape from the corona through jet advection. For an adopted jet speed $v_{\rm jet}\simeq 0.5c$, the characteristic escape timescale is
\begin{equation}
 t_{\rm esc}\simeq\frac{R_{\rm c}}{v_{\rm jet}}
 \simeq5\times10^{-4}R_{\rm c,10}M_5
 \left(\frac{v_{\rm jet}}{0.5c}\right)^{-1}\ {\rm s}.
\end{equation}
Figure.~\ref{fig:timescales} shows the escape, cooling, and acceleration timescales of protons in the corona, together with the resulting maximum proton energy.
For sufficiently high proton energy of $E_p\gtrsim 50\,{\rm TeV}$, $p\gamma$ dominates over escape, making photomeson production effectively saturated. The efficiency of $p\gamma$ is determined by
\begin{equation}
\begin{aligned}
f_{p\gamma}
&\simeq
\frac{t_{p\gamma}^{-1}}
{t_{\rm esc}^{-1}+t_{p\gamma}^{-1}}\\
&\simeq
\left[
1+0.3\,
R_{{\rm c},10}
M_{5}^{-1}
T_{7.15}^{-3}
\left(\frac{v_{\rm jet}}{0.5c}\right)
\right]^{-1} \simeq 0.75.
\end{aligned}
\label{Eq:PhotomesonEfficiency}
\end{equation}
Therefore, the escaping fraction via jet advection can be calculated by $f_{\rm esc} \simeq 1-f_{p\gamma} \simeq 0.25$. 

Photomeson interactions produce neutral and charged pions, whose decays generate gamma rays and neutrinos, respectively. The gamma rays produced within the X-ray corona are largely absorbed through photon–photon and magnetic pair production ($\gamma\gamma$ and $\gamma B$), and the secondary electron-positron pairs undergo electromagnetic cascades; Before decaying into neutrinos, the charged pions produced via $p\gamma$ interactions and their daughter muons may also be re-accelerated and suffer synchrotron cooling in the strong coronal magnetic field. We therefore account for these effects phenomenologically by applying separate exponential cutoffs to the pion-decay and subsequent muon-decay contributions to the neutrino spectrum. The cutoff energies are $E_{\nu,\pi}^{\rm cut}=0.25E_{\pi,\max}$ and $E_{\nu,\mu}^{\rm cut}=E_{\mu,\max}/3$, where the maximum pion and muon energies are determined by balancing acceleration against synchrotron cooling. 

\begin{figure*}[t]
\centering
\includegraphics[width=0.80\textwidth]{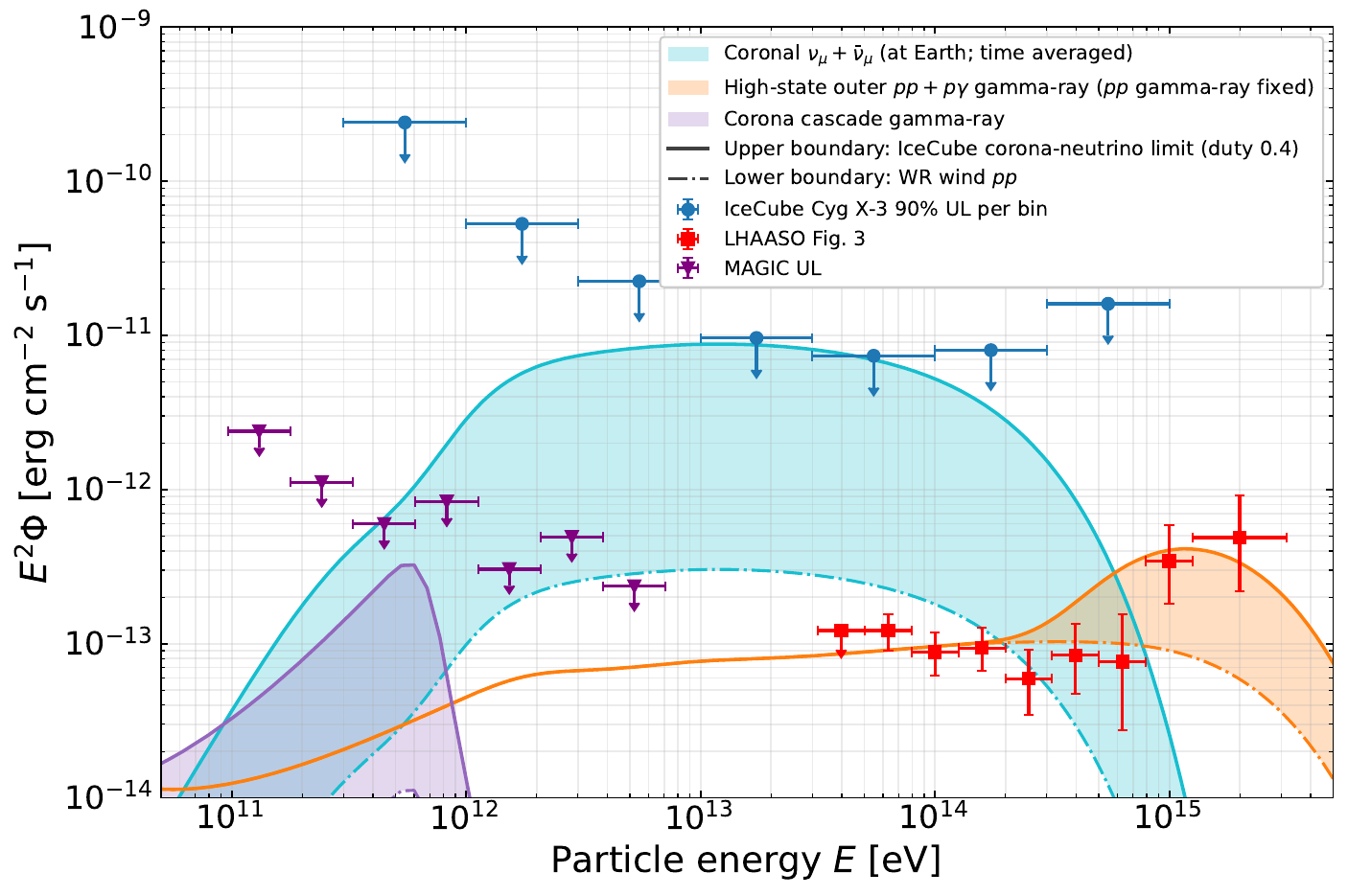}
\caption{Multimessenger spectra of Cyg~X-3. The cyan and purple bands show, respectively, the time-averaged coronal $\nu_\mu+\bar{\nu}_\mu$ and cascade gamma-ray emission, obtained by multiplying the high-state spectra by a duty cycle of $\zeta_{\rm duty}\simeq 0.4$. The orange band shows the  gamma-ray emission that is generated by cosmic rays escaping into the binary environment.  The dot-dashed lower boundary corresponds to $L_{p,\min}=2\times10^{36}\,{\rm erg\,s^{-1}}$ in an undisturbed spherical WR wind, which provides the highest $pp$ efficiency and the minimum proton luminosity required to explain the LHAASO emission. The solid upper boundary corresponds to the maximum luminosity $L_{p,\max}=5\times10^{37}\,{\rm erg\,s^{-1}}$ allowed by the IceCube upper limit. All quoted proton luminosities refer to the high state.  As $L_p$ increases, the circum-binary gas column density is reduced to keep the sub-PeV gamma-ray emission fixed, while the gamma-rays produced by interactions with WR stellar photons becomes higher. The $\gamma\gamma$ absorption due to the stellar photons from the companion star is also included. MAGIC upper limits \citep{MAGIC2026}, LHAASO measurements \citep{LHAASO2026}, and IceCube 90\% confidence-level upper limits \citep{Abbasi2022} are shown for comparison. }
\label{fig:multimessenger}
\end{figure*}

\section{Multimessenger Emission from Cyg X-3}
\label{sec:external}
Protons escaping from the X-ray corona are assumed to be advected along the jet before escaping into the binary environment. The magnetic confinement for the protons in the jet weakens as their Larmor radii approach the jet radius. In particular, an inferred magnetic field of $\sim20\,{\rm G}$ at the GeV emission height $H_{\rm GeV}\simeq2.8\times10^{11}\,{\rm cm}$ is too weak to confine tens-of-PeV protons on the modeled jet scale \citep{Zhang2026}. Thus they should be released from the jet at an escaping site, whose height is denoted by $H_{\rm esc}$. A release height of a few $10^{10}\,{\rm cm}$ is favored by the fit of \citet{Wan2026}, although the location is not tightly constrained. Therefore, $H_{\rm esc}=3\times 10^{10}\,{\rm cm}$ is used as an illustrative value. We further assume that those protons propagate ballistically on binary scales, with negligible magnetic deflection after escaping from the jet.

Escaping protons would interact with two types of targets in the binary environment. Interactions with the stellar radiation field produce gamma rays through the $p\gamma$ channel, with an efficiency determined by the photon density and collision geometry, while collisions with the circum-binary wind materials produce an additional $pp$ component, whose efficiency depends on the gas column density encountered by the protons. The latter is particularly uncertain since the gas distribution from Cyg~X-3 is not well known.

\citet{Wan2026} proposed a possible configuration in which a fast outflow from the accretion disk interacts with the denser and slower WR stellar wind. The two winds are separated by a contact surface set approximately by their momentum fluxes. If the disk wind pushes WR material away from the paths of escaping protons, those protons encounter less gas and produce fewer gamma rays through $pp$ collisions. A weaker or more collimated disk wind would allow the same proton population to interact with denser WR material. In this proposed scenario, the gas column density encountered by escaping protons depends on the disk wind state and may vary considerably.

For reference, we consider a spherical WR wind with mass-loss rate $\dot M_{\rm WR}=10^{-5}M_\odot\,{\rm yr^{-1}}$ and terminal velocity $v_{\rm WR}=1000\,{\rm km\,s^{-1}}$. Motivated by studies of the accretion environment and outflows of Cyg~X-3 \citep{Vilhu2023,Veledina2024,Wan2026}, we take the disk-wind parameters $\dot M_{\rm DW}=10^{-6}M_\odot\,{\rm yr^{-1}}$ and $v_{\rm DW}=0.1c$. The gas densities of the two winds may differ by about two orders of magnitude at binary scales. We follow the binary-scale $pp$ and $p\gamma$  interaction treatment of \citet{Wan2026}, with details in Appendix~\ref{app:external}.
The practical circum-binary gas column may lie between those of the pure WR-wind and disk-wind scenarios. To describe the resulting uncertainty in the $pp$ interaction efficiency, we define the effective target-gas column as $N_{\rm H}\equiv\int n_{\rm gas}(l)\,dl$, where $l$ is the distance from the proton release site along the line of sight trajectory. At a proton energy of $E_p=1\,{\rm PeV}$, the binary-scale $pp$ optical depth is $\tau_{pp}\simeq N_{\rm H}\sigma_{pp}^{\rm inel}$, with $\sigma_{pp}^{\rm inel}\simeq6\times10^{-26}\,{\rm cm^2}$ the inelastic hadronuclear cross section \citep{Kelner2006}. In our calculation, $\tau_{pp,{\rm WR}}\simeq0.15$ for the stellar wind scenario, whereas $\tau_{pp,{\rm DW}}\simeq2\times10^{-3}$ for the disk wind scenario.
On binary scales, the optically thin $pp$ gamma-ray yield is approximately proportional to $N_{\rm H}$, whereas the $p\gamma$ yield depends mainly on the stellar radiation field and collision geometry. We vary $N_{\rm H}$ and the injected coronal proton power $L_p$ to reproduce the sub-PeV LHAASO flux.

Figure.~\ref{fig:multimessenger} shows the multimessenger spectra originated from protons accelerated within the corona. The blue and purple bands represent the time-averaged coronal neutrino and cascade gamma-ray emission, respectively, while the orange band shows the high-state gamma-ray emission produced by escaped protons interacting with the circum-binary gas and stellar radiation. We calculate the high-state neutrino spectrum from the injected coronal protons and multiply it by a duty cycle of $\zeta_{\rm duty}=0.4$, assuming negligible emission outside the high state. Matching line styles indicate the same proton luminosity across all three components.
The undisturbed WR wind scenario offers the largest gas column among the cases considered and requires the minimum proton luminosity of $L_{p,\min}=2\times10^{36}\,{\rm erg\,s^{-1}}$ that can account for the LHAASO PeV observation. The corresponding multimessenger emissions are shown in the dot-dashed curve. The maximum allowed high-state proton luminosity is therefore set by requiring the coronal neutrino emission to remain below the published IceCube limit \citep{Abbasi2022}. Comparing this time-averaged spectrum with the IceCube limit gives the maximum allowed proton luminosity of $L_{p,\max}=5\times10^{37}\,{\rm erg\,s^{-1}}$. The corresponding spectra are shown by the solid curves. At this luminosity, maintaining the sub-PeV  gamma-ray flux requires $N_{\rm H}\simeq0.04N_{\rm H}^{\rm WR}$, still above the disk-wind reference column. A pure disk wind would therefore require a higher coronal proton luminosity to account for the LHAASO data, causing the predicted neutrino flux to exceed the current IceCube limit by a factor of a few.
Meanwhile, the stellar radiation field remains unchanged, and $p\gamma$ interactions with stellar photons produce the PeV hump for higher proton luminosity.

\section{Discussion and Conclusions}\label{sec:discussion}
As microquasars are scaled-down analogs of AGNs with similar accretion processes, their compact coronae are natural candidate sites for proton acceleration. We have investigated whether protons accelerated in the compact corona of Cyg~X-3 can produce an observable neutrino component below current IceCube upper limits and contribute to the LHAASO gamma-ray emission after escape.
In the corona, rapid photomeson cooling requires acceleration close to the Bohm limit to reach tens of PeV. These high-energy protons produce neutrinos via the $p\gamma$ process and the accompanying gamma rays are absorbed and reprocessed through electromagnetic cascades.
We also account for synchrotron cooling and re-acceleration of charged pions and muons produced in the $p\gamma$ interactions.
Comparison of the time-averaged coronal neutrino spectrum with the IceCube limit sets the upper boundary of the allowed proton luminosity of $L_{p,{\max}}\simeq 5\times10^{37} \,{\rm erg\,s^{-1}}$. 
In our calculation, $\sim25\%$ of the high-energy protons escape from the corona through jet advection and subsequently escape from the jet, propagating ballistically on binary scales and interacting with the surrounding gas and radiation fields, potentially contributing to the LHAASO emission. 
The external wind environment is uncertain. An undisturbed WR wind provides the largest target column among the environments considered, requiring the minimum proton luminosity to reproduce the high-state LHAASO emission and thus defining the lower boundary of the coronal proton luminosity of $L_{p,{\min}}\simeq2\times10^{36} \,{\rm erg\,s^{-1}}$. In a pure disk-wind environment, coronal protons cannot account for the LHAASO emission without overproducing neutrinos relative to the IceCube upper limit. 
The practical environment may lie between these two cases, leaving room for coronal protons to explain the LHAASO emission without violating current neutrino limits.

The maximum high-state escaping cosmic-ray power integrated above $1\,{\rm TeV}$ is $f_{\rm esc}L_{p,\max}^{> 1\,{\rm TeV}} \simeq 7.5 \times 10^{36} \,{\rm erg\,s^{-1}}$, which is lower than the $\sim3\times10^{38}(a/z_j)\,{\rm erg\,s^{-1}}$ estimated by \citet{LHAASO2026} and $\sim 5.8\times10^{37}\,{\rm erg\,s^{-1}}$ estimated by \citet{Wan2026}. This lower proton luminosity is partly due to a harder proton spectrum, $s=2$. 
The time-averaged escaping cosmic-ray luminosity at $1\,{\rm PeV}$ is calculated by $f_{\rm esc}\zeta_{\rm duty} e^{-\tau_{pp}} E_p^2Q_p(1\,{\rm PeV}) \simeq 7.6 \times 10^{35}\,{\rm erg\,s^{-1}}$. It would require $\sim 100$ such systems to match the power per logarithmic energy interval required to maintain the Galactic PeV cosmic-ray flux, $E_p^2Q_{p,\rm Gal}(1\,{\rm PeV})\sim4\times10^{38}(D_{\rm PeV}/4\times10^{30}\,{\rm cm^2\,s^{-1}})\,{\rm erg\,s^{-1}}$, estimated from standard steady-state diffusion \citep{Strong2007,Lipari2014}. Therefore, if PeV protons in microquasars are predominantly accelerated in the coronae considered in our scenario, we do not expect the microquasar population to dominate Galactic PeV cosmic rays. Conversely, if microquasars are responsible for Galactic PeV cosmic rays, there is likely an efficient particle acceleration site beyond the coronae.

To conclude, Cyg~X-3 provides a test of hadron acceleration in the compact corona through neutrino observation. More sensitive neutrino observations, especially during well-characterized gamma-ray and X-ray states, can constrain the coronal proton power. A neutrino flux within the predicted band would remain consistent with a coronal origin for the protons powering the PeV gamma rays, whereas a future upper limit below its lower boundary would exclude this interpretation under our model assumptions. Together with future PeV spectra and variability measurements, these observations can test whether the corona can serve as an extreme particle accelerator and whether an additional acceleration region beyond the corona is required.

\appendix
\section{Binary-scale Interaction Efficiencies}\label{app:external}

For the external calculation we retain the separation $a=2.65\times10^{11}\,{\rm cm}$ adopted in the earlier binary model \citep{Zdziarski2018,Antokhin2022,Wan2026}. We apply a binary--jet geometry and ballistic propagation framework similar with the one from \citet{Wan2026}, where the proton trajectory is parameterized by the distance $l$ from its release position. The proton release height $H_{\rm esc}$ is set as $3 \times 10^{10}\,{\rm cm}$, which is coherent with the best-fit value from \citet{Wan2026}. The WR star is approximated as a blackbody with radius $R_\star=10^{11}\,{\rm cm}$ and temperature $T_\star=10^5\,{\rm K}$ \citep{Crowther2007}. Along a proton path $\bm r(l)$, the photomeson optical depth is
\begin{equation}
 \tau_{p\gamma}(E_p)=\int dl\int d\epsilon\, d\Omega_\star
 n_\star(\epsilon, \Omega_\star)
 \left[(1-\mu(\bm r))\right]\,\sigma_{p\gamma}(E_p,\epsilon,\mu).
\end{equation}
Here $\epsilon$ is the target-photon energy, $n_\star$ is the differential photon density at the stellar surface approximated by $n_\star(\epsilon,\Omega_\star)=2/(hc)^3\left[\epsilon^2/\exp(\epsilon/k_BT_\star)-1\right]$, and $\mu$ denotes the cosine of the proton--photon collision angle. For the WR wind we use a target density written as
\begin{equation}
 n_{\rm w}(r)=\frac{\dot M_{\rm WR}}{4\pi r^2v_{\rm w}(r)m_p},\qquad
 v_{\rm w}(r)=v_{\rm WR}\left(1-\frac{R_\star}{r}\right),
\end{equation}
at a distance $r(l)$ from the star. With the wind parameters given in Section~\ref{sec:external} \citep{Koljonen2017}, the $pp$ optical depth along the proton path is
\begin{equation}
 \tau_{pp}(E_p)=\int dl\,n_{\rm w}\left(r\right)\,\sigma_{pp}^{\rm inel}(E_p).
\end{equation}
Here $\sigma_{pp}^{\rm inel}$ is the inelastic hadronuclear cross section \citep{Kelner2006}. For other wind configurations, the local gas density $n_{\rm gas}$ replaces $n_{\rm w}$ in the integral. The probability of at least one interaction is $1-\exp(-\tau_i)$ for $i=pp,p\gamma$, which is further averaged at 12 orbital phases for the jet ($j = 1$) and counterjet ($j=-1$) separately.
\begin{equation}
\overline{P}_{i}(E_p)=\frac{1}{24}
\sum_{j=\pm 1}\sum_{k=1}^{12}
\left[1-e^{-\tau_{i,j}(E_p,\phi_k)}\right].
\end{equation}
The resulting gamma-ray emission is calculated using $E_\gamma\simeq0.1E_p$. With the energy-dependent proton escape fraction $f_{\rm esc}(E_p)$ and $\gamma\gamma$ absorption, we obtain
\begin{equation}
E_\gamma^2\Phi_\gamma^i=
\xi_i\overline P_i(E_p)
\frac{E_p^2Q_p(E_p)f_{\rm esc}(E_p)}
{4\pi d^2}
e^{-\tau_{\gamma\gamma}(E_\gamma)},
\end{equation}
where $\xi_{p\gamma}=1/2$, $\xi_{pp}=1/3$ and $d=10\,{\rm kpc}$ \citep{Reid2023}.

In the two-wind model, the ratio of momentum fluxes is
\begin{equation}
 \eta_{\rm w}=\frac{\dot M_{\rm DW}v_{\rm DW}}
 {\dot M_{\rm WR}v_{\rm WR}}.
\end{equation}
The wind contact surface follows the thin-shell solution from \citet{Canto1996}, whose geometry regulates the gas column density encountered by escaping protons without directly affecting the radiation produced inside the corona. 
The actual shape and stability of the contact surface remain model dependent.

\begin{acknowledgments}
This work is supported by the
National Natural Science Foundation of China (grant
Nos. 12333006, 12121003 and 12393852), National SKA Program of China (2025SKA0110104), the
Fundamental Research Funds for the Central Universities (KG202502), and the Basic Research Program of Jiangsu under Grant No.~BK20250059. We are grateful to the High Performance Computing Center of
Nanjing University for doing the numerical calculations in this
paper on its blade cluster system.
\end{acknowledgments}

\bibliographystyle{aasjournalv7}
\bibliography{ms}

\end{document}